\documentclass[10pt,twocolumn,letterpaper]{article}
\usepackage[margin=0.75in,columnsep=0.25in,footskip=0.35in]{geometry}
\usepackage[T1]{fontenc}
\usepackage{newtxtext,newtxmath}
\usepackage{newunicodechar}
\newunicodechar{θ}{\ensuremath{\theta}}
\newunicodechar{μ}{\ensuremath{\mu}}
\newunicodechar{−}{\ensuremath{-}}
\newunicodechar{⁰}{\textsuperscript{0}}
\newunicodechar{⁻}{\textsuperscript{\ensuremath{-}}}
\newunicodechar{²}{\textsuperscript{2}}
\newunicodechar{¹}{\textsuperscript{1}}
\newunicodechar{°}{\ensuremath{^\circ}}
\newunicodechar{±}{\ensuremath{\pm}}
\usepackage{graphicx}
\usepackage[font=small,labelformat=empty,justification=justified,singlelinecheck=false]{caption}
\usepackage{titlesec}
\usepackage{enumitem}
\usepackage{microtype}
\usepackage{xurl}
\usepackage[hidelinks,pdfauthor={},pdftitle={Livelier: Presentation Slides, Simulations, Experimental Measurements, and Class Polls—All in One App and on Student Devices}]{hyperref}
\usepackage{fancyhdr}
\titleformat{\section}{\normalsize\bfseries}{}{0pt}{}
\titlespacing*{\section}{0pt}{1.1\baselineskip}{0.4\baselineskip}
\providecommand{\tightlist}{\setlength{\itemsep}{0pt}\setlength{\parskip}{0pt}}
\fancypagestyle{plain}{\fancyhf{}\fancyfoot[L]{\footnotesize The following article has been submitted to The Physics Teacher. After it is published, it will be found at \url{https://pubs.aip.org/aapt/pte}.}\fancyfoot[R]{\footnotesize\thepage}}
\title{\vspace{-0.6in}\Large\bfseries Livelier: Presentation Slides, Simulations, Experimental Measurements, and Class Polls---All in One App and on Student Devices}
\author{\normalsize Larry Engelhardt, Francis Marion University, Florence, SC}
\date{}
\begin{document}
\maketitle
Physics is a visual subject. Motion, fields, and waves are learned through pictures and graphs, ideally interactive ones, which is why simulations from PhET,\textsuperscript{1} Open Source Physics,\textsuperscript{2} and Desmos\textsuperscript{3} are so widely used. Students also bring ideas about force and motion that survive ordinary instruction,\textsuperscript{4} so Peer Instruction,\textsuperscript{5} interactive lecture demonstrations,\textsuperscript{6} and predict--observe--explain\textsuperscript{7} all ask each student to commit to an answer first, which puts the misconceptions where they can be tested; students who predict a demonstration's outcome learn more from it than students who only watch.\textsuperscript{8} The two belong together: a simulation or an experimental measurement means the most just after the prediction it tests. This article describes ``Livelier,'' presentation software\textsuperscript{9} that is free for teaching; keeps a class's predictions, simulations, and experimental measurements together on the same slides during class; and allows a teacher to export the class presentation as an interactive HTML file with simulations and experimental measurements included.\textsuperscript{10} The examples here are from physics, but the polls and simulations work just as well to study molecules in chemistry or cells in biology.

Livelier allows every student (or group of students) to answer on a phone or a laptop, through thirteen different kinds of class polls; a click then sends the slide's simulation to each device, displayed under that student's own prediction. Predict--observe--explain, Peer Instruction, and think--pair--share come as ready-made sequences. The simulation can come from four sources: any existing simulation that runs in a web browser, including over 900 that are searchable from within Livelier; Livelier's built-in force and dynamics simulations; a large language model (LLM) such as ChatGPT writing a new simulation from a sentence; and an LLM modifying an existing one. A live Desmos graph can be embedded on a slide too, and so can a field in 2D or 3D: a potential with its equipotential lines (in 2D) or surfaces (in 3D), and the force as arrows (computed live from the gradient). And the test of a prediction can be a live experiment, run on the same slide: a Vernier motion detector or a PASCO Smart Cart graphs the motion as the class watches, without switching to separate data-collection software. Technology alone does not do the teaching: Rensselaer's studio physics course taught Newtonian concepts no better than lectures until such methods were added.\textsuperscript{11} Livelier makes them easier to run from the slides we already use. Slides are built in an editor like PowerPoint's; Livelier converts a whole folder of PowerPoint lectures at once, with their animations, equations, and ink included. Equations can be typed as LaTeX or built in a GUI equation editor, and a derivation lined up on its equals signs can arrive one line per click, or the derivation can be expanded or collapsed with a click. It runs on Mac and Windows and provides a presenter view that serves as the command center on the teacher's laptop during class. Videos at livelier.org\textsuperscript{9} show it in use.

\section{Committing to an answer: polls}\label{committing-to-an-answer-polls}

\begin{figure*}[t]
\centering
\includegraphics[width=\textwidth]{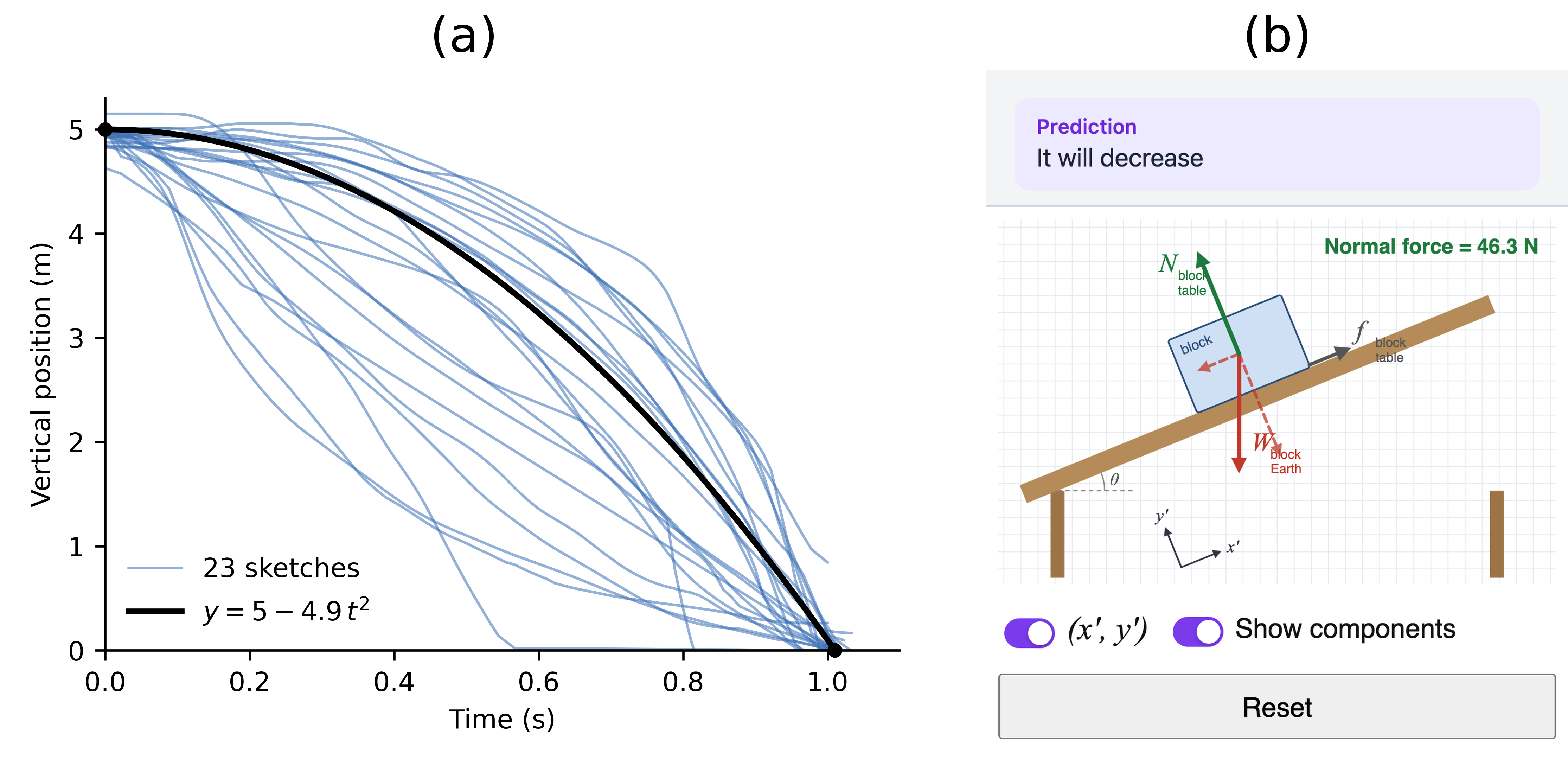}
\caption{\textbf{Fig. 1.} (a) SESAPS audience's sketches of height versus time for a dropped rock, with the answer, y = 5 − 4.9t² (in m), in black. (b) The phone page for the same presentation's normal-force question, showing the submitted prediction above the simulation in which each student lifts the (simulated) table, with the weight's components displayed along the tilted axes.}
\end{figure*}

Figure 1 shows the responses to a sketch poll from a regional APS meeting (SESAPS, November 2026), where I asked the audience to sketch on their phones: height versus time for a rock dropped from a height of 5 m. (A video of the talk is posted at livelier.org.\textsuperscript{9}) Sketches arrived first in the laptop's presenter view, which the audience cannot see; then one keypress put all of them on the room's screen. A second keypress revealed the correct answer on the screen and on each device, where each person also saw how close they were. Next, the audience was shown a plot of velocity versus time for a falling beach ball, whose terminal velocity was about −3 m/s. A number poll then asked for the acceleration at t = 0.5 s, and each device provided Slope and Area tools, allowing each person to ``do calculus'' by tapping and dragging within the plot. The slope of the curve was −1.39 m/s², far from −9.8 m/s², and the median audience response was −1.31 m/s².

Students can answer on whatever the teacher allows: a phone, a laptop, or one laptop per group. They scan the slide's QR code or type a short URL, with nothing to install and no account. The answers reach the teacher's computer through a temporary Cloudflare tunnel with end-to-end encryption, and presentations and students' answers stay on the teacher's computer. (Some school networks block such tunnels, so check that first.) The polls let students pick (multiple choice, choose and explain, ranking), type (number, short answer, fill-in-the-blank), draw (sketches, vectors, pictures), tap a picture (which is/are, where is/are), measure a graph, or let their simulation submit its result automatically. Classroom response systems that collect sketches and rankings already exist,\textsuperscript{12} but here the question, the class's answers, and the simulation share the slide, and multiple-choice questions on imported PowerPoint slides can automatically become live polls.

From the Livelier editor, one dialog builds a ready-made sequence on a slide with each click opening a poll, showing its results, sending the simulation to the students, or asking again. In Peer Instruction,\textsuperscript{5} students answer again after talking to their neighbors; in that second round each device also shows the student's first answer. For example, in the same SESAPS presentation, 26 of 46 people initially answered that the normal force on a block decreases when a table is tilted. A click then sent the simulation to every phone, and after a minute of lifting the table themselves and talking to their neighbors, 50 of 52 responded correctly {[}Fig. 1(b){]}.

\section{Running the class: the presenter view}\label{running-the-class-the-presenter-view}

While the class sees only the slides, the teacher's laptop shows the presenter view. Like PowerPoint's, it has the notes and the next click; unlike PowerPoint's, it also runs the class. From it, the teacher opens and closes polls, watches the answers arrive, chooses which sketches, short answers, drawings, or force diagrams to project, and lets the class upvote them from their devices; sends a simulation to the students' devices and takes it back; changes a simulation's sliders, or switches a model's forces on and off; and asks an impromptu question (sketches included) from its ``Ask the class'' box.

\section{Simulations: on every screen, from a search or a sentence}\label{simulations-on-every-screen-from-a-search-or-a-sentence}

Once the class has committed to a prediction, a click sends the slide's simulation to every student's device, where each student runs it on their own, right next to their prediction {[}Fig. 1(b){]}. The simulation can be one that already exists: in Livelier, one search returns over 900 simulations, from PhET, Open Source Physics, Trinket, and others, and inserts the chosen one with its credit. AI-written physics simulations are not new to these pages: TPT has published an article on building them\textsuperscript{13} and several shorter pieces in its AI@TPT column.\textsuperscript{14} What Livelier adds is the trip from the LLM to the classroom screen. The teacher types one sentence into Livelier: ``a ball falling with air resistance, a slider for the drag, and a graph of its velocity.'' Livelier then wraps this sentence in the instructions an LLM needs; the teacher pastes that request into any LLM's chat (free ones included) and pastes the answer back.\textsuperscript{15} The simulation appears on the slide in pieces (the picture, each graph, each slider, etc.), each of which can be repositioned and resized, and faded in on its own click, so the teacher can wait to display the plot of the simulated results until the class has predicted it. The pieces can even be spread across several slides, all sharing one running simulation. Changing a simulation takes one more sentence: ``add a graph of the kinetic energy.'' The pieces keep their places. This works on a teacher's own simulations and on Open Source Physics simulations, so a teacher can add a slider or a graph to a simulation they already use. An LLM can also edit a whole presentation. Livelier then shows the teacher which slides and simulations it changed, and the presentation stays as it was until the teacher clicks ``Apply changes.'' Credit travels with every simulation: one click on the Credit button in the slide's corner shows its maker, its license, whether AI helped, and any change from the original, both in class and in the students' copy.

\section{Theoretical models and experimental data, live on the same slide}\label{theoretical-models-and-experimental-data-live-on-the-same-slide}

There is another route for creating mechanics simulations, with no LLM and no code: Livelier provides a form to type the net force (e.g., −mg + bv² for the beach ball), parameters with units, initial values, and the numerical method (e.g., Euler or RK45) and time step. The slide then shows this model, typeset as mathematics, along with the numerical results. Editable force laws in class are not new,\textsuperscript{2,16} but here the model is on the projected slide.

\begin{figure*}[t]
\centering
\includegraphics[width=\textwidth]{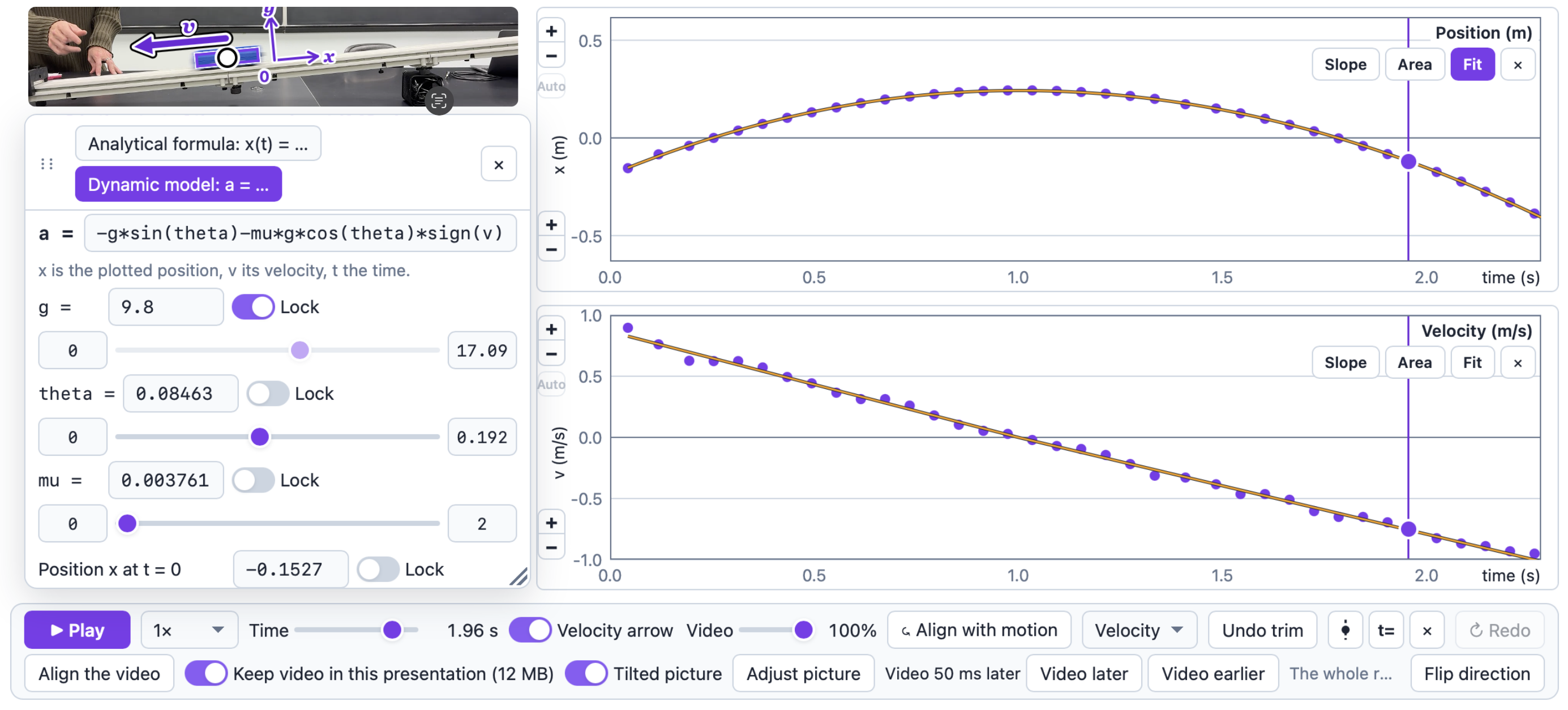}
\caption{\textbf{Fig. 2.} A PASCO Smart Cart rolling up and back down a tilted track, on one slide at one moment of playback: the camera's video with the measured velocity drawn as an arrow on the cart; the model typed following ``a ='', with a slider for each parameter, g locked at 9.8 m/s², and the track's angle θ = 0.0846 ± 0.0008 rad (4.8°) and the friction coefficient μ = 0.0038 ± 0.0004 fitted; and the measured position and velocity (points) with the fitted model (curves). The uncertainties are one standard error.}
\end{figure*}

Figure 2 shows a Livelier slide with data collected live during a presentation: video and PASCO Smart Cart data from a cart rolling up and back down a ramp. (Similar data can also be collected with Vernier Go Direct sensors.) On the video, an arrow for the measured velocity rides the cart, and an outline marks where the measured position puts it. With two independent experimental measurements of the motion, the video's scale checks itself: if the scale is off, the outline drifts from the cart in the video, and dragging it back corrects it. The ``Video'' slider in Fig. 2 fades the real video into an animation drawn from the measurements. The ``Fit'' button (1) fits a model to the measured points using either an analytical formula or a dynamical model that is numerically integrated; then (2) draws the model's curves on the plots; and (3) displays the value of each fitting parameter with its uncertainty. The whole slide, with its video, data, and model, can be played back and modified as a student copy,\textsuperscript{10} where each student can vary the model's parameters with sliders and watch the curve change.

\section{Sharing: the students' copy and the Community Library}\label{sharing-the-students-copy-and-the-community-library}

At the end of class, one click sends the day's slides to students as an interactive HTML file in a shared folder, with working simulations starting where the class left them, and poll results as displayed in class. Some examples of slides that were exported from Livelier are provided at livelier.org/exports, including an example from my quantum mechanics class that the students interacted with as a homework assignment after class.\textsuperscript{10} The Livelier Community Library has just opened and is growing: teachers submit a presentation, or a single slide, under a Creative Commons license they choose, and can open and adapt others' submissions.

\section{Availability and how it was made}\label{availability-and-how-it-was-made}

I started building Livelier in September 2026; the first of nearly 100 alpha testers signed up in early October; and the public beta version was released in late November at livelier.org for Mac and Windows.\textsuperscript{9} This rapid development was entirely enabled by the explosion of agentic-coding tools in 2026 and would not have been possible in 2025. Specifically, I used Claude Code to write Livelier, which consists of about 300,000 lines of code, including an automated test suite that runs on every change. (The dynamics simulations' RK45 results agree with SciPy's solve\_ivp to about 10\(^{-10}\).) I often say ``we live in Star Trek now'' because software development today is nothing like it was one year ago, and I hope that Livelier will be the presentation software that physics teachers choose to use aboard the Starship Enterprise!

\section{Acknowledgments}\label{acknowledgments}

This material is based upon work supported by the National Science Foundation under Grant No.~2337050. I thank Susan Engelhardt for porting Livelier to Windows; the alpha testers for their feedback, especially Todd Zimmerman and Paul Way; Vernier and PASCO for permission to work with their sensors; and Desmos for permission to embed their graphs. Claude (Anthropic), used through Claude Code, helped search and check the literature for this article and edit its text; every reference was checked against its source by the author.

\section{References}\label{references}

\begingroup\footnotesize

\begin{enumerate}[leftmargin=1.6em,itemsep=1pt]
\def\labelenumi{\arabic{enumi}.}
\tightlist
\item
  C. E. Wieman, W. K. Adams, P. Loeblein, and K. K. Perkins, ``Teaching physics using PhET simulations,'' \emph{Phys. Teach.} \textbf{48}, 225--227 (2010).
\item
  W. Christian, F. Esquembre, and L. Barbato, ``Open Source Physics,'' \emph{Science} \textbf{334}, 1077--1078 (2011).
\item
  Desmos graphing calculator, \url{https://www.desmos.com/calculator} (accessed 2026-12-03).
\item
  L. C. McDermott, ``Millikan Lecture 1990: What we teach and what is learned---Closing the gap,'' \emph{Am. J. Phys.} \textbf{59}, 301--315 (1991).
\item
  C. H. Crouch and E. Mazur, ``Peer Instruction: Ten years of experience and results,'' \emph{Am. J. Phys.} \textbf{69}, 970--977 (2001).
\item
  D. R. Sokoloff and R. K. Thornton, ``Using interactive lecture demonstrations to create an active learning environment,'' \emph{Phys. Teach.} \textbf{35}, 340--347 (1997).
\item
  R. White and R. Gunstone, \emph{Probing Understanding} (Falmer Press, London, 1992).
\item
  C. Crouch, A. P. Fagen, J. P. Callan, and E. Mazur, ``Classroom demonstrations: Learning tools or entertainment?'' \emph{Am. J. Phys.} \textbf{72}, 835--838 (2004).
\item
  Livelier, \url{https://livelier.org/} (accessed 2026-12-03); videos are linked from its home page.
\item
  Interactive slides exported from Livelier, listed at \url{https://livelier.org/exports}: the SESAPS presentation from Fig. 1, \url{https://livelier.org/sesaps.html}; the data collection from Fig. 2, including its video, measurements, and model, \url{https://livelier.org/motion.html}; and slides from my quantum mechanics course, \url{https://livelier.org/quantum.html} (accessed 2026-12-03).
\item
  K. Cummings, J. Marx, R. Thornton, and D. Kuhl, ``Evaluating innovation in studio physics,'' \emph{Am. J. Phys.} \textbf{67}, S38--S44 (1999).
\item
  J. Schell, B. Lukoff, and E. Mazur, ``Catalyzing learner engagement using cutting-edge classroom response systems in higher education,'' in \emph{Increasing Student Engagement and Retention Using Classroom Technologies}, edited by C. Wankel and P. Blessinger (Emerald, Bingley, UK, 2013), pp.~233--261.
\item
  Y. Ben-Zion, R. E. Zarzecki, J. Glazer, and N. D. Finkelstein, ``Leveraging AI for rapid generation of physics simulations in education: Building your own virtual lab,'' \emph{Phys. Teach.} \textbf{63}, 424--427 (2025).
\item
  For example, Y. He, J. Yang, and Y. Zheng, ``Creating your own interactive simulation using an LLM: A simple pendulum case study,'' \emph{Phys. Teach.} \textbf{63}, 702--703 (2025); the column's entries are listed at \url{https://aapt.org/Publications/AI-Physics-Tools.cfm} (accessed 2026-12-03).
\item
  On a computer with Claude Code, an AI coding assistant, one button in Livelier makes the round trip instead. Livelier itself needs no LLM account. Each simulation an LLM writes runs in a sandbox, with no access to the presentation or the teacher's files, and sends nothing out.
\item
  V. D. Teodoro and R. G. Neves, ``Mathematical modelling in science and mathematics education,'' \emph{Comput. Phys. Commun.} \textbf{182}, 8--10 (2011).
\end{enumerate}

\endgroup
\end{document}